\documentclass[aps,prl,twocolumn,reprint,floatfix,superscriptaddress,amsmath,amssymb]{revtex4-2}

\usepackage{graphicx}
\usepackage[dvipsnames]{xcolor}
\usepackage[colorlinks=true,linkcolor=MidnightBlue,citecolor=MidnightBlue,urlcolor=MidnightBlue]{hyperref}

\makeatletter
\newcommand{\prlsection}[1]{%
  \par\textcolor{blue}{\textit{#1:}---}\@ifnextchar\par{}{\space}%
}
\makeatother

\begin{document}

\title{A panorama of the fractional quantum Hall effect through the lens of bootstrap}

\author{Qiang Gao}
\email{qianggao@mit.edu}
% \homepage[Personal webpage: ]{https://qianggao-lab.github.io/qianggao.github.io/}
\affiliation{Department of Physics, Massachusetts Institute of Technology, Cambridge, MA 02139, USA}

\author{Taige Wang}
\email{tgwang@mit.edu}
\affiliation{Materials Research Laboratory, Massachusetts Institute of Technology, Cambridge, MA 02139, USA}
\affiliation{Department of Physics, Harvard University, Cambridge, MA 02138, USA}

\date{\today}

\begin{abstract}
In a strong magnetic field, quenching kinetic energy leaves Coulomb repulsion in a partially filled Landau level controlled by a single continuous parameter, the filling fraction $\nu$, which drives transitions among fractional quantum Hall (FQH) liquids, composite-fermion Fermi seas, and Wigner crystals. Experiments probe this entire phase diagram continuously through the chemical potential $\mu(\nu)$, whereas unbiased wave-function methods are restricted to isolated rational fillings. Building on our thermodynamic-limit FQH bootstrap, we show that because $\nu$ enters the semidefinite relaxation solely as a continuous input in the constraint vector, one convex program sweeps $\nu$ continuously across the infinite plane, and convex duality yields $\mu(\nu)$ analytically from the optimal Lagrange multipliers at each filling without finite differences. Across $0.1 \le \nu \le 1/2$ in the lowest Landau level (LLL), we resolve negative compressibility between incompressible states, smooth gapless behavior across $\nu = 1/2$, and upward incompressible steps at $\nu = 1/3$ and $2/5$, providing a \textit{panoramic} view of the whole LLL, up to a particle-hole conjugation. Furthermore, including gate and Dirac-sea screening in monolayer graphene gives \textit{parameter-free} agreement with experimental $\mu(\nu)$ data to within $0.5$~meV on average across the compressible regime. Our method thus opens a unified pathway to map thermodynamic phase diagrams across strongly correlated quantum Hall systems.
\end{abstract}

\maketitle
\raggedbottom

\begin{figure*}[t]
  \centering
  \includegraphics[width=\textwidth]{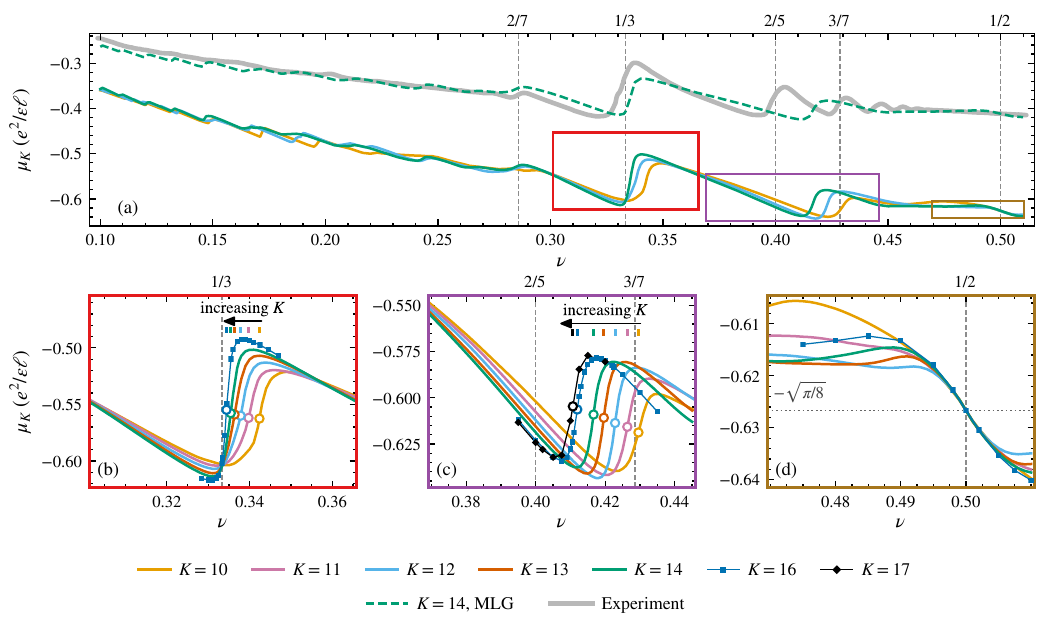}
  \caption{Panorama of the chemical potential $\mu_K(\nu)$ of the lowest Landau level from the optimal dual variables of the window-$K$ relaxation in Eq.~\eqref{eq:mu}.
  (a)~Full sweeps for bare Coulomb interactions at $K=10$, $12$, and $14$ (solid curves), screened monolayer graphene interaction at $K=14$ ($K=14$, MLG, green dashed curve), and experimental data from Ref.~\cite{Yang2021} at $B=14$~T (gray curve, $e^2/(\epsilon\ell)=52.5$~meV at $\epsilon=4$, offset fixed by the particle--hole sum rule). Colored boxes mark the zoom regions in (b)--(d).
  (b)--(d)~Close-ups near $\nu=1/3$, $2/5$, and $1/2$ for bare Coulomb at $K=10$ to $14$ and $16$, plus $K=17$ in (c). Vertical dashed lines mark the labeled fractions, open circles and top ticks in (b),(c) track the half-height centers $\nu_c$ with increasing $K$ (arrows), and the horizontal dotted line in (d) marks $\mu(1/2)=-\sqrt{\pi/8}\,e^2/(\epsilon\ell)$.}
  \label{fig:panorama}
\end{figure*}

\prlsection{Introduction}
In a strong perpendicular magnetic field, quenching the kinetic energy of two-dimensional electrons turns Coulomb repulsion in a single Landau level into a pure many-body problem controlled by one continuous parameter, the filling fraction $\nu$. Varying $\nu$ alone sweeps the ground state through incompressible Laughlin~\cite{Tsui1982,Laughlin1983} and hierarchy or Jain composite-fermion (CF) liquids with fractionally charged excitations~\cite{Haldane1983,Halperin1984,Jain1989,JainBook}, compressible CF Fermi seas at even-denominator fillings~\cite{HLR1993}, and Wigner crystals at low density~\cite{Lam1984,Levesque1984,Tsui2024}. Experimentally, chemical-potential and compressibility measurements capture all of these regimes in one continuous sweep of carrier density, resolving incompressible gaps as upward steps in $\mu(\nu)$ separated by regions of negative electronic compressibility. First observed in semiconductor heterostructures~\cite{Eisenstein1992,Eisenstein1994} and imaged locally with single-electron transistors~\cite{Martin2004,Feldman2012}, these features have now been tracked with high precision across graphene Landau levels alongside thermodynamic and tunneling gap probes~\cite{Yang2021,Assouline2024,Hu2025,Assouline2026}. Here we ask whether unbiased microscopic theory can achieve the same continuous thermodynamic view directly from the bare Hamiltonian of an infinite Landau level.

Existing wave-function methods cannot sweep $\nu$ continuously without bias because they tie the filling to a discrete Hilbert space. Exact diagonalization~\cite{HaldaneRezayi1985,Fano1986} and finite-system density-matrix renormalization group (DMRG)~\cite{Shibata2001,Feiguin2008} access only isolated rational fillings at finite particle number, where state-dependent spherical flux shifts~\cite{WenZee1992} and finite-size effects at compressible fillings~\cite{Yoshioka1984,Shibata2003} complicate finite-difference estimates of $\mu(\nu)$. Dedicated gap methods avoid macroscopic density differences by computing single-quasiparticle energies directly: spherical flux insertion shifts the flux by one quantum at fixed particle number~\cite{HaldaneRezayi1985,Morf2002}, while segment DMRG on infinite cylinders~\cite{Zaletel2013,Zaletel2015,Assouline2024,WangMolecules2026} embeds localized $\pm e^*$ excitations inside a uniform ground state to extract chemical-potential jumps and quasiparticle addition energies. However, uniform cylinder DMRG still requires a unit cell commensurate with $\nu$, and segment DMRG relies on a gapped parent state at an isolated rational $\nu^*$, preventing continuous sweeps across compressible fluids and transitions~\cite{Yang2021,Assouline2024}. Variational Hartree--Fock~\cite{YoshiokaLee1983,MakiZotos1983} and Monte Carlo~\cite{MorfHalperin1986,JainKamilla1997,Archer2013,Ortiz1993} reach dense fillings only by fixing a trial phase.

Semidefinite bootstrap methods bypass wave functions altogether by minimizing the energy over all correlation functions compatible with quantum positivity, so every feasible dual point certifies a rigorous lower bound~\cite{Rattazzi2008,Poland2019,Nakata2001,Zhao2004,Nakata2008,Mazziotti2012,Lin2020,Han2020,Kull2024,Fawzi2024a,Fawzi2024b}. Following an initial formulation on finite tori~\cite{Gao2025}, we recently introduced a many-body bootstrap for fractional quantum Hall (FQH) systems directly in the thermodynamic limit~\cite{OurTDL}, obtaining certified lower bounds on the ground-state energy and also ground-state properties on the infinite plane. While Ref.~\cite{OurTDL} benchmarked energies at fixed fractions, how to extract thermodynamic derivatives continuously across the phase diagram has not previously been addressed. Here we show that our thermodynamic-limit bootstrap naturally yields a continuous, unbiased \textit{panorama} of $\mu(\nu)$ across an entire Landau level, without finite differences.

The key is that in our thermodynamic-limit bootstrap, the positive semidefinite cone and interaction functional are independent of density, and $\nu$ enters solely as a continuous real input in the linear constraint vector, so one convex program at fixed window size $K$ serves every $\nu\in(0,1)$. Just as Lagrange multipliers in mechanics give generalized forces without re-solving at displaced coordinates, convex duality turns the optimal dual multipliers at a single filling $\nu$ directly into the analytical derivative $\mu_K(\nu)$, eliminating finite-difference step errors and ensuring that any jump of $\mu_K(\nu)$ is upward like a physical charge gap.

\begin{figure}[tbp]
  \centering
  \includegraphics[width=\columnwidth]{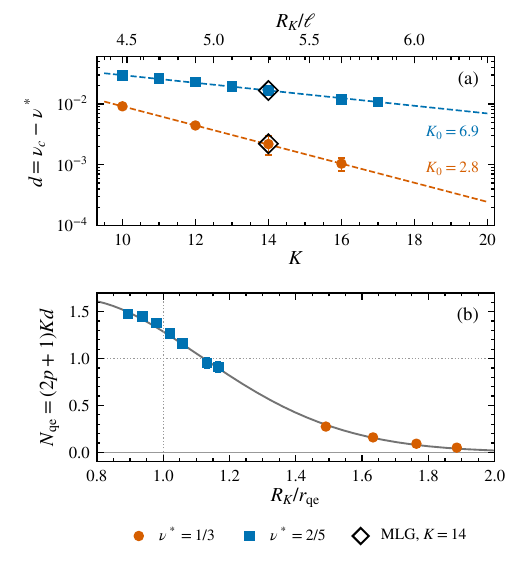}
  \caption{Convergence and composite-fermion scaling of the step shift.
  (a)~Step-center offset $d=\nu_c-\nu^*$ at $\nu^*=1/3$ and $2/5$ versus $K$ (bottom) and $R_K=\sqrt{2K}\,\ell$ (top), with grid-resolution error bars~\cite{SM}, exponential fits $d=d_0\,e^{-K/K_0}$ (dashed), and screened MLG at $K=14$ (open diamonds).
  (b)~Excess quasielectrons per window $N_{\mathrm{qe}}=(2p+1)Kd$ versus $x=R_K/r_{\mathrm{qe}}$ with CF quasielectron radius $r_{\mathrm{qe}}=(2p+1)\ell$, joint fit $N_{\mathrm{qe}}=a\,x^2 e^{-bx^2}$ (solid), and guides $N_{\mathrm{qe}}=1$ and $R_K=r_{\mathrm{qe}}$ (dotted).}
  \label{fig:offset}
\end{figure}

\begin{figure}[tbp]
  \centering
  \includegraphics[width=\columnwidth]{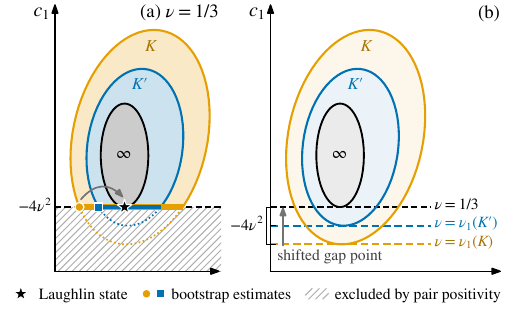}
  \caption{Origin of the quasielectron step shift for Haldane's $V_1$ model near $\nu=1/3$. Ovals sketch correlation sets allowed at window sizes $K<K'$ and in the physical limit ($\infty$) prior to pair positivity, projected onto $c_1=4\nu(\pi_1-\nu)$ and a second coordinate, with $c_1<-4\nu^2$ ($\pi_1<0$, hatched) excluded by pair positivity.
  (a)~At $\nu=1/3$, the physical set meets $\pi_1=0$ only at the Laughlin state (star), whereas finite-$K$ sets meet it along an optimal face (thick), where pure $V_1$ picks an interior point and Coulomb selects an endpoint (circle, square). The arrow shows the convergence of the bootstrap ground states to the Laughlin state with increasing $K$.
  (b)~As $\nu$ grows, the floor $-4\nu^2$ descends (dashed) and still intersects the window-$K$ set up to $\nu_1(K)>1/3$, shifting the rise of $\mu_K$ upward~\cite{note:shift}. The arrow shows the convergence of the gap center to $1/3$ with increasing $K$.}
  \label{fig:schematic}
\end{figure}

Sweeping $\nu$ across the lowest Landau level (LLL) up to $K=17$ orbitals in Fig.~\ref{fig:panorama}, we resolve negative compressibility between fractions, a smooth CF Fermi sea across $\nu=1/2$, and incompressible steps at $\nu=1/3$ and $2/5$. Extending the objective functional to monolayer graphene (MLG) with gate and Dirac-sea screening~\cite{Yang2021}, we find parameter-free agreement with experimental $\mu(\nu)$ data to within $0.5$~meV on average across the compressible regime. At the incompressible steps, finite correlation range systematically shifts each jump onto the quasielectron side, as shown in Fig.~\ref{fig:offset}. Using Haldane's $V_1$ model as an exact prototype in Fig.~\ref{fig:schematic} and generalizing via composite fermions, we show that dilute quasiholes are captured locally whereas excluding quasielectrons of cyclotron radius $r_{\mathrm{qe}}$ requires correlations across $r_{\mathrm{qe}}$, collapsing the $1/3$ and $2/5$ shifts onto one universal curve in $R_K/r_{\mathrm{qe}}$.

\prlsection{Chemical potential from bootstrap duality}
Rather than diagonalizing a finite cluster with edges or a flux shift, our thermodynamic-limit bootstrap~\cite{OurTDL} optimizes the reduced density matrix of a local window of $K$ orbitals on the infinite plane, defined as the polar cap of an infinitely large Haldane sphere~\cite{Haldane1983,OurTDL}. In units of the magnetic length $\ell$, these orbitals span a disk of radius $R_K\equiv\sqrt{2K}\,\ell$, growing from $4.5\ell$ at $K=10$ to $5.8\ell$ at $K=17$, inside which we enforce fermionic positivity and translation- and rotation-invariant two-, three-, and four-body electron correlations. Outside $R_K$, the disk couples to global density-fluctuation positivity at all wavelengths via the guiding-center structure factor, with explicit constraints and bound certification detailed in Ref.~\cite{OurTDL} and the Supplemental Material~\cite{SM}. Projected two-body interactions enter solely as a linear cost functional of the pair correlations, and the minimum $e_K(\nu)$ bounds the exact ground-state energy per particle $e(\nu)$ from below, tightening with $K$.

Rescaling the window density matrices by $1/\nu$ removes $\nu$ from every positivity and translation-invariance constraint~\cite{OurTDL,SM}, bringing the primal relaxation at fixed $K$ to the conic form
\begin{equation}
e_K(\nu) = e(1) + \min_{x\in\mathcal{K}}\bigl\{c\cdot x \;:\; A x = b(\nu)\bigr\},
\label{eq:primal}
\end{equation}
where $e(1)$ is the filled-level energy per particle, equal to $-\sqrt{\pi/8}\,e^2/(\epsilon\ell)$ for bare LLL Coulomb repulsion. Here the cone $\mathcal{K}$, operator $A$, and interaction vector $c$ are all independent of $\nu$, while $\nu$ enters only the right-hand-side vector $b(\nu)$ through terms of order $\nu^{-1}$, $1$, and $\nu$ in the trace, orbital-density, and structure-factor sum rules~\cite{SM}.

Passing to the dual program gives $\mu_K(\nu)=\partial[\nu e_K(\nu)]/\partial\nu$ directly, where $\nu e_K(\nu)$ is the relaxed energy per flux quantum. Because $\mathcal{K}$, $A$, and $c$ are independent of $\nu$, the dual feasible set $\mathcal{Y}=\{y : c - A^{\mathsf{T}}y \in \mathcal{K}^*\}$ is identical for all $\nu\in(0,1)$, and multiplying Eq.~\eqref{eq:primal} by $\nu$ writes $\nu e_K(\nu)=\max_{y\in\mathcal{Y}} u_y(\nu)$ as the upper envelope of quadratic polynomials $u_y(\nu)\equiv \nu\,b(\nu)\cdot y + \nu\,e(1)$~\cite{SM}. Because a uniform uncorrelated state lies strictly inside the feasible cone for every $0<\nu<1$, the optimal dual set $\mathcal{Y}^*(\nu)$ is nonempty and compact~\cite{BoydVandenberghe,SM}, and Danskin's theorem~\cite{Danskin1966} yields the exact one-sided derivatives
\begin{equation}
\mu_K(\nu^\pm) = \frac{\partial[\nu e_K(\nu)]}{\partial\nu^\pm} = \operatorname*{max\,/\,min}_{y^*\in\mathcal{Y}^*(\nu)} \frac{\partial u_{y^*}(\nu)}{\partial\nu}.
\label{eq:mu}
\end{equation}

Three advantages follow immediately. First, wherever the optimal dual point $y^*$ is unique, $\mu_K(\nu)=\partial_\nu u_{y^*}(\nu)$ is continuous and read off analytically from one optimization at $\nu$ with zero finite-difference error, matching fine-grid finite differences of $\nu e_K$ to within $2\times 10^{-5}\,e^2/(\epsilon\ell)$ away from steps~\cite{SM}. Second, because $\nu e_K(\nu)$ is an upper envelope of smooth parabolas, $\mu_K(\nu^+)\ge\mu_K(\nu^-)$ holds identically: any jump of $\mu_K(\nu)$ must be upward like a physical charge gap $(e/e^*)\Delta > 0$, never downward. Third, since only $b(\nu)$ varies with $\nu$, each solution initializes neighboring fillings to accelerate sweeps across the level~\cite{SM}.

\prlsection{Lowest-Landau-level panorama}
Before adding device screening, we map the ideal LLL with bare Coulomb interactions across $0.1\le\nu\le 0.51$ in Fig.~\ref{fig:panorama}, combining full sweeps at $K=10$, $12$, and $14$ with dense grids near $\nu=1/3$ and $1/2$ up to $K=16$ and near $\nu=2/5$ up to $K=17$. Particle--hole conjugation requires $\mu(\nu)+\mu(1-\nu)=2e(1)=-\sqrt{\pi/2}\,e^2/(\epsilon\ell)$. Even though our window constraints enforce translation invariance only on electron correlations without hole constraints, a full-level $K=10$ check obeys this sum rule to $4\times 10^{-5}\,e^2/(\epsilon\ell)$ between $2/5$ and $3/5$~\cite{SM}, and every $K$ recovers $\mu(1/2)=-\sqrt{\pi/8}\,e^2/(\epsilon\ell)$ to within $3\times 10^{-7}\,e^2/(\epsilon\ell)$ at half filling in Fig.~\ref{fig:panorama}(d).

Over $0.1\le\nu\le 0.3$, $\mu_K(\nu)$ falls with an average slope near $-0.9\,e^2/(\epsilon\ell)$, capturing the negative compressibility between FQH liquids, while across $\nu=1/2$ it passes smoothly at every $K$ with a steeper, symmetric descent characteristic of the gapless CF Fermi sea. Prominent upward steps appear near $\nu=1/3$ and $2/5$ at every $K$, and at their particle--hole conjugates $2/3-0.0089$ and $3/5-0.0295$ in the full-level $K=10$ check~\cite{SM}. Measuring step height from local minimum to subsequent maximum and step center $\nu_c(K)$ at half height, the $1/3$ step grows from $0.082\,e^2/(\epsilon\ell)$ at $K=10$ to $0.125\,e^2/(\epsilon\ell)$ at $K=16$, while the $2/5$ step stays between $0.055$ and $0.060\,e^2/(\epsilon\ell)$ for $K=12$ to $17$. Higher-denominator fractions below $1/3$, such as $2/7$, $2/9$, and $1/5$, are not resolved at $K\le 14$: only a weak feature appears near $\nu=2/7$ for $K\ge 12$, while below $\nu\lesssim 0.25$ finite window size produces narrow kinks analyzed below.

\prlsection{Monolayer graphene}
Graphene heterostructures offer a clean testbed where chemical-potential sensing with a proximal layer~\cite{Yang2021,Assouline2024,Assouline2026}, local imaging~\cite{Feldman2012,Tsui2024}, and scanning tunneling spectroscopy~\cite{Hu2025} probe FQH energetics quantitatively. Here we test our relaxation against continuous $\mu(\nu)$ data in the zeroth Landau level $N=0$ of MLG at $B=14$~T from Ref.~\cite{Yang2021}. Exchange interactions split the four spin and valley flavors of MLG so each fills sequentially as an isolated Landau level. Because $N=0$ Dirac spinors occupy only the lowest cyclotron orbital on one sublattice, their projected form factor matches the nonrelativistic LLL identically. Every positivity and translation-invariance constraint therefore carries over unchanged, and the device enters solely through $V(q)$ in the energy functional~\cite{SM}.

We adopt the screened interaction specified for this device in Ref.~\cite{Yang2021}~\cite{SM}. Top and bottom graphite gates at $d_1=44$~nm and $d_2=85$~nm across hexagonal boron nitride with $\epsilon_{\mathrm{hBN}}=4$ and dielectric anisotropy $\epsilon_\parallel/\epsilon_\perp=6.6/3.0$ screen bare repulsion into $V_0(q)$. Virtual interband transitions of the massless Dirac sea across all four flavors further screen $V_0(q)$ into $V(q)=V_0(q)/[1-V_0(q)\Pi(q)]$ within the static random-phase approximation (RPA) at $\alpha_G=e^2/(\hbar v_F)=1.85$~\cite{Yang2021,SM}. By Dirac particle--hole symmetry, the interband polarization $\Pi(q)$ is independent of partial filling $\nu$ inside $N=0$. Together, gate and Dirac-sea screening lower the interaction scale by about one third while keeping $V(q)$ independent of $\nu$, so Eq.~\eqref{eq:mu} still extracts $\mu_K(\nu)$ from a single optimization at each filling. Fixing the experimental voltage offset via the sum rule $\int_0^1\mu(\nu)\,d\nu=e(1)$ sets $\mu(1/2)=e(1)=-0.412\,e^2/(\epsilon_{\mathrm{hBN}}\ell)=-21.6$~meV~\cite{SM}.

With zero adjustable parameters, the screened $K=14$ curve tracks the experimental $\mu(\nu)$ closely across the entire compressible regime in Fig.~\ref{fig:panorama}(a). Away from the $1/3$ and $2/5$ steps, theory and experiment differ by $0.45$~meV on average across $0.10\le\nu\le 0.51$, below $1\%$ of the bare scale $e^2/(\epsilon_{\mathrm{hBN}}\ell)=52.5$~meV and comparable to the residual change between $K=10$ and $14$~\cite{SM}. From $\nu=0.1$ to $0.5$, $\mu(\nu)$ drops by $7.8$~meV for screened MLG versus $8.7$~meV in experiment, whereas bare Coulomb gives $14.0$~meV, confirming that gate and Dirac-sea screening are essential for quantitative accuracy. Agreement persists below $\nu\le 0.25$, where transport and STM imaging reveal a pinned Wigner crystal~\cite{Yang2021,Tsui2024}, showing that short-range correlations govern the background $\mu(\nu)$ even without long-range crystalline order. At $\nu=1/3$ and $2/5$, disorder broadens the experimental steps around $\nu=0.331$ and $0.398$ to heights of $6.2$ and $3.3$~meV~\cite{Yang2021,Assouline2024}, whereas finite correlation range at $K=14$ rounds our clean steps from below to $4.2$ and $2.1$~meV at shifted centers $\nu_c=0.3355$ and $0.4166$. Screening lowers step heights by about $30\%$ while leaving $\nu_c$ unchanged within $10^{-4}$ at $2/5$ and grid resolution at $1/3$ in Fig.~\ref{fig:offset}(a), showing that the shift is insensitive to the tail of $V(q)$.

\prlsection{Finite-window geometry and step shift}
Although $e_K(\nu)\le e(\nu)$ bounds the energy from below everywhere, differentiating a lower bound need not bound $\mu(\nu)$. Finite correlation range produces two systematic signatures in Fig.~\ref{fig:panorama}: the incompressible steps at $1/3$ and $2/5$ shift onto the quasielectron side $\nu_c > \nu^*$, and narrow kinks appear in the dilute regime $\nu\lesssim 0.25$. Both stem from the boundary geometry of the finite-$K$ cone, while their opposite scaling with $K$ separates genuine charge gaps from finite-window kinks. In Fig.~\ref{fig:offset}(a), the step offset $d=\nu_c-\nu^*$ decays exponentially with $K$, falling from $0.009$ at $K=10$ to $0.001$ at $K=16$ for $\nu^*=1/3$ and from $0.030$ at $K=10$ to $0.011$ at $K=17$ for $\nu^*=2/5$. Neither the long-range tail of $V(q)$, cut off by screening in Fig.~\ref{fig:offset}(a), nor hole and long-wavelength constraints tested in the Supplemental Material~\cite{SM} move $\nu_c$, isolating the finite window radius $R_K=\sqrt{2K}\,\ell$.

Haldane's pseudopotential $V_1$, which penalizes relative-angular-momentum $m=1$ pairs of weight $\pi_1\ge 0$, makes this asymmetry transparent in Fig.~\ref{fig:schematic}. Minimizing the pair energy $2\pi_1$~\cite{SM} searches a convex superset of physical correlations that shrinks with $K$ above the exact floor $\pi_1\ge 0$, written as $c_1\equiv 4\nu(\pi_1-\nu)\ge -4\nu^2$~\cite{Gao2025}. Below $\nu=1/3$, Laughlin quasiholes avoid $m=1$ pairs completely and cost zero $V_1$ energy, so $e_K=e=0$ is exact. Because the $\nu=1/3$ Laughlin state is the densest physical state with $\pi_1=0$~\cite{Haldane1983}, the physical set touches the floor at a single point marked by the star in Fig.~\ref{fig:schematic}(a) and lifts off for $\nu>1/3$ across the charge gap.

A finite window $R_K$, however, cannot enforce exclusion at arbitrary distances. At $\nu=1/3$ the relaxed set meets $\pi_1=0$ along an extended face, where pure $V_1$ selects an interior point and Coulomb selects an endpoint~\cite{Gao2025}. At higher density it continues to allow unphysical $\pi_1=0$ solutions up to $\nu_1(K)>1/3$ in Fig.~\ref{fig:schematic}(b), just as finite-torus relaxations allow $\pi_1=0$ solutions at $\nu=10/27$~\cite{Gao2025}. Between $1/3$ and $\nu_1(K)$, extra electrons enter at zero $V_1$ cost, delaying the step of $\mu_K$ to $\nu_1(K)$, while the nested domains in Fig.~\ref{fig:schematic} ensure that $\nu_1(K)$ decreases monotonically with $K$. Physically, dilute quasiholes are local zero modes of $V_1$, whereas excluding over-packed electrons above $1/3$ requires correlations beyond $R_K$.

At higher Jain fractions $\nu^*=p/(2p+1)$ such as $2/5$, no two-body LLL parent Hamiltonian vanishes on the quasihole side and $\pi_1>0$ throughout. Writing $\delta_K(\nu)=e(\nu)-e_K(\nu)\ge 0$ for the energy underestimate per particle gives
\begin{equation}
\mu_K(\nu) = \mu(\nu) - \frac{\partial[\nu\,\delta_K(\nu)]}{\partial\nu}.
\label{eq:deficit}
\end{equation}
Integrating $\nu\,\mu_K'(\nu)$ by parts across the rounded step shows that symmetric errors around $\nu^*$ only round the jump, and constant per-quasiparticle energy errors only reduce its height~\cite{SM}. Shifting the step center to $\nu_c>\nu^*$ requires $\partial_\nu(\nu\delta_K)$ just above $\nu^*$ to exceed its high-density slope, meaning the finite window underestimates dilute quasielectrons more strongly than dense ones~\cite{SM}.

Composite-fermion theory~\cite{Jain1989,JainBook} sets the length scale of this quasielectron error. At $\nu^*=p/(2p+1)$, fractional charge $e^*=e/(2p+1)$ rescales the guiding-center commutator $[R_x^*,R_y^*]=-i(\ell^*)^2$ to $(\ell^*)^2=\hbar/(e^* B)=(2p+1)\ell^2$, giving $\ell^*=\sqrt{2p+1}\,\ell$. Above $p$ filled $\Lambda$ levels, an added quasielectron occupies level $n=p$ with cyclotron radius $r_{\mathrm{qe}}=\sqrt{2p+1}\,\ell^*=(2p+1)\ell$, equal to $3\ell$ at $1/3$ and $5\ell$ at $2/5$, larger than the $n=p-1$ quasihole radius $\sqrt{2p-1}\,\ell^*$.

When $R_K\lesssim r_{\mathrm{qe}}$, a quasielectron overflows the window and its exclusion cost is underestimated. Scaling the unresolved quasielectron density with the orbit area $\pi r_{\mathrm{qe}}^2$ and the Gaussian radial tail of Landau-level orbitals in $x=R_K/r_{\mathrm{qe}}$ gives $\rho_{\mathrm{qe}}\simeq (a/\pi r_{\mathrm{qe}}^2)\,e^{-bx^2}$, and multiplying by the window area $\pi R_K^2=2\pi K\ell^2$ yields a simple scaling form for the excess quasielectrons in the window,
\begin{equation}
N_{\mathrm{qe}} = (2p+1)Kd = a\,x^2 e^{-bx^2}.
\label{eq:nqe}
\end{equation}
Plotting $N_{\mathrm{qe}}$ against $x$ in Fig.~\ref{fig:offset}(b) collapses both fractions onto Eq.~\eqref{eq:nqe} with $a=8.3\pm 0.2$ and $b=1.86\pm 0.02$, over non-overlapping ranges of $x$~\cite{SM}. Near $R_K\approx r_{\mathrm{qe}}$ at $2/5$ the window holds $N_{\mathrm{qe}}\approx 1$ quasielectron, whereas for $R_K\approx 1.5\,r_{\mathrm{qe}}$ to $1.9\,r_{\mathrm{qe}}$ at $1/3$ the Gaussian tail drives $N_{\mathrm{qe}}$ from $0.27$ at $K=10$ to $0.05$ at $K=16$. Since $x^2=2K/(2p+1)^2$, Eq.~\eqref{eq:nqe} gives exponential decay $d=d_0\,e^{-K/K_0}$ in Fig.~\ref{fig:offset}(a) with $K_0=(2p+1)^2/(2b)$, matching $K_0=2.8\pm 0.2$ at $1/3$ and $6.9\pm 0.2$ at $2/5$ and projecting $d<10^{-3}$ at $2/5$ for $K\gtrsim 33$ assuming $d_\infty=0$~\cite{SM}.

Finally, the same cone-boundary geometry explains both why our symmetric relaxation captures the background $\mu(\nu)$ of the low-density Wigner crystal in Fig.~\ref{fig:panorama}(a) and why narrow kinks appear for $\nu\lesssim 0.25$. At low density, Coulomb repulsion favors local equilateral-triangle arrangements of nearby electrons even without long-range crystalline order~\cite{BonsallMaradudin1977,Lam1984,Tsui2024}. Preserving rotational symmetry averages over the overall orientation of each three-electron cluster while retaining its internal shape inside the three-body density matrix, where $\ell$ quantizes cluster area $\propto D\ell^2$ through the internal relative angular momentum $D$. Rotating an equilateral triangle by $2\pi/3$ cyclically permutes three spin-polarized fermions with sign $+1$ while multiplying an angular-momentum-$D$ state by $e^{-i2\pi D/3}$, so angular-momentum projection constructively selects the magic sequence $D=3q$ of rotating three-electron molecules and cancels equilateral configurations for $D\neq 3q$~\cite{LaughlinThree1983,MaksymChakraborty1990,Maksym1996,YannouleasLandman2003,YannouleasLandman2007,SM}.

In an infinite system, continuously shrinking electron spacing $\propto\ell/\sqrt{\nu}$ shifts weight smoothly across consecutive $D=3q$ shells, producing a smooth $\mu(\nu)$. In a finite window $R_K$, however, the relaxation lowers its energy bound by holding tighter, costlier shells at zero weight until increasing density forces them to open, just as $\pi_1$ lifts off from zero in Fig.~\ref{fig:schematic}(b). When a tighter shell is forced open, the marginal repulsion cost of added density rises abruptly, causing an upward jump in $\mu_K=\partial_\nu(\nu e_K)$ at identical fillings for bare Coulomb and screened MLG~\cite{SM}. At $K=10$, three-body weight below $\nu\approx 0.172$ resides in the larger shells $D=21$ and $24$, whereas $D=18$ and $\pi_7$ stay zero until $\nu\approx 0.172$, near the scale $3/D=1/6$, where both open abruptly~\cite{SM}. Unlike the incompressible steps at $1/3$ and $2/5$, whose heights grow or saturate as $\nu_c\to\nu^*$, this finite-window jump drops tenfold from $0.019$ at $K=10$ to $0.002\,e^2/(\epsilon\ell)$ at $K=14$.

\prlsection{Discussion}
Because $\nu$ enters our thermodynamic-limit bootstrap solely through the constraint vector, one convex program per window size maps $\mu_K(\nu)$ continuously across a Landau level from its dual multipliers without finite differences. In the LLL, this unbiased curve matches MLG data across the compressible regime to below $1\%$ of the Coulomb scale with no free parameters, while its quasielectron step shifts decay exponentially once $R_K$ exceeds $r_{\mathrm{qe}}$. Within an isolated polarized higher Landau level, orbital form factors modify only the two-body objective vector and particle--hole-breaking three-body Landau-level-mixing terms couple linearly to our existing three-body blocks. The unchanged conic program therefore applies directly to candidate non-Abelian even-denominator FQH states in semiconductor quantum wells~\cite{Willett1987,MooreRead1991} and in bilayer graphene, where magnetic and displacement fields continuously tune orbital mixing and the projected interaction~\cite{Zibrov2017,Assouline2024,Hu2025,Assouline2026}. Generalizing the local window to multicomponent flavors and periodic Bloch bands offers a route toward level-crossing transitions and moir\'e fractional Chern insulators.

\prlsection{Acknowledgments}
The authors thank the MIT Office of Research Computing and Data (ORCD) for providing computational resources. The authors used AI models, specifically Anthropic Claude Opus 5.5, OpenAI GPT 6.2 Sol, and Google Gemini 4, for plotting the results and auditing the writing. Q.G. acknowledges support from the National Science Foundation (NSF) Designing Materials to Revolutionize and Engineer our Future (DMREF) Grant No.~6955166. T.W. acknowledges support from the Harvard Quantum Initiative Fellowship and the Simons Collaboration on Ultra-Quantum Matter through Simons Foundation Grant No.~651440.

\nocite{Helmberg1996,Kojima1997,Monteiro1997,Mehrotra1992,TrugmanKivelson1985}
\bibliography{references}

\end{document}